\documentclass[conference,letterpaper]{IEEEtran}
\usepackage[letterpaper,margin=1in]{geometry}
\usepackage[T1]{fontenc}
\usepackage{amsmath,amssymb}
\usepackage{graphicx}
\usepackage{booktabs}
\usepackage{tabularx}
\usepackage{placeins}
\usepackage{cite}
\usepackage[hidelinks]{hyperref}
\usepackage{microtype}
\usepackage{balance}
\usepackage{enumitem}
\setlist[itemize]{leftmargin=*,nosep}
\newcommand{\AoI}{\mathrm{AoI}}
\newcommand{\PDR}{\mathrm{PDR}}
\newcommand{\ASR}{\mathrm{ASR}}
\newcommand{\DR}{\mathrm{DR}}
\newcommand{\FPR}{\mathrm{FPR}}
\title{Safety-Message Freshness and Security Under DSRC-Like and C-V2X-Like Impairments}
\author{\IEEEauthorblockN{Mohamed Elgouhary}\IEEEauthorblockA{Lane Department of Computer Science and Electrical Engineering\\West Virginia University, Morgantown, WV, USA\\Email: mae00018@mix.wvu.edu}}
\begin{document}\maketitle
\begin{abstract}
Vehicle-to-everything (V2X) communication supports cooperative awareness by distributing periodic state beacons among nearby road users. This paper studies how packet loss, one-way latency, and jitter affect the freshness of received safety information under representative DSRC-like and C-V2X-like application-layer impairment profiles. A reproducible simulator generates 10-Hz basic-safety-message-like beacons from 20 vehicles and measures packet delivery ratio, end-to-end delay, age of information (AoI), stale rate, and time-to-awareness after a temporary disruption. The study also injects spoofed and Sybil identities and evaluates a lightweight kinematic plausibility filter using attack success, detection, and false-positive rates. Results show that loss primarily drives stale-state events, whereas jitter raises delay and AoI tails. Under the selected profiles, the C-V2X-like regime exhibits lower delay and AoI tails than the DSRC-like regime. Tight plausibility thresholds improve spoof detection but can reject legitimate messages, while plausible Sybil identities increase perceived density and freshness degradation under a load proxy. These findings characterize application-layer sensitivity rather than standards-compliant PHY/MAC performance.
\end{abstract}

\section{Introduction}
Connected and automated vehicles depend on timely wireless updates for intersection safety, platooning, and cooperative perception. Dedicated short-range communications (DSRC) based on IEEE 802.11p/WAVE and cellular V2X (C-V2X) based on LTE/5G sidelink provide different access and resource-management mechanisms~\cite{ieee80211p,ieee1609_3,3gpp36885,3gpp37985}. Comparing them only through average delay or packet delivery can hide a key safety concern: the receiver may hold an old state even when some packets are delivered. Age of information (AoI) explicitly measures this staleness~\cite{kaul2012realtime,sun2017update,yates2021aoi}.

This work converts wireless impairments into application-level freshness outcomes and jointly examines communication and trust. The contributions are:
\begin{itemize}
\item a transparent 10-Hz beacon simulator with loss, latency, jitter, burst-loss, and blackout recovery controls;
\item an application-layer comparison using PDR, delay, AoI, stale rate, and time-to-awareness (TTA);
\item spoofing and Sybil experiments with a kinematic plausibility filter and threshold-sweep analysis; and
\item an explicit validity boundary separating the selected impairment profiles from standards-compliant DSRC or C-V2X performance claims.
\end{itemize}

\section{Background and Related Work}
DSRC uses contention-based channel access and the WAVE protocol family for local vehicular broadcasting~\cite{kenney2011dsrc,ieee1609_3}. C-V2X introduced sidelink mechanisms and evolved toward NR V2X for broader use cases and stricter reliability requirements~\cite{seo2016lte,naik2019c}. Surveys emphasize that both technologies remain sensitive to congestion, mobility, channel propagation, scheduling, and deployment assumptions~\cite{abboud2016interworking,boban2018use,lu2014connected,molisch2011vehicular}. Prior application and simulation studies also illustrate how IEEE 802.11p and LTE-V2V behavior depends on the selected traffic, resource-allocation, and offloading assumptions~\cite{bazzi2017ieee,cecchini2017lte}. Therefore, the present paper uses ``DSRC-like'' and ``C-V2X-like'' only to label two controlled impairment regimes.

Security research has identified spoofing, replay, Sybil behavior, jamming, and credential abuse as major risks in cooperative vehicular systems~\cite{raya2007securing,papadimitratos2008secure,petit2015potential,hasrouny2017vanet}. Public-key infrastructures support authentication and pseudonym management, but application-level misbehavior detection is still needed when authenticated nodes send false data~\cite{khodaei2015key,van2016survey,bouchouia2023survey}. This study uses a deliberately simple physical-plausibility filter as a baseline rather than a complete security solution.

\begin{figure*}[t]\centering\includegraphics[width=0.96\textwidth]{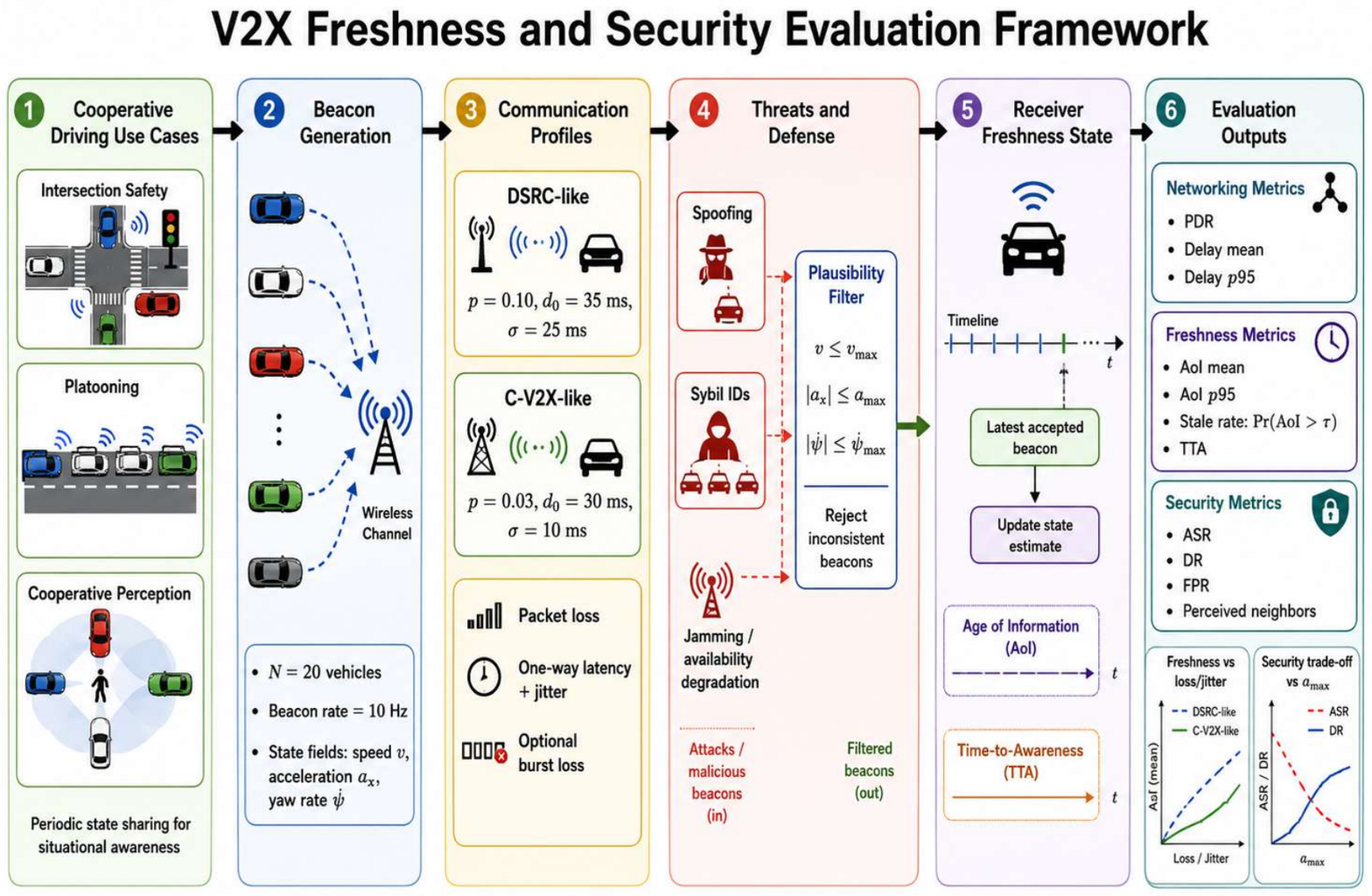}\caption{Application-layer V2X evaluation workflow. The diagram is schematic: DSRC-like and C-V2X-like denote selected impairment profiles, not complete PHY/MAC implementations.}\label{fig:workflow}\end{figure*}

\section{System Model and Experimental Protocol}
\subsection{Beacon and channel model}
Twenty legitimate vehicles transmit beacons at $f_b=10$ Hz for 60 s. Each message contains speed $v$, longitudinal acceleration $a_x$, and yaw rate $\dot\psi$. The payload is conceptually aligned with periodic cooperative-awareness messaging such as SAE J2735 basic safety messages~\cite{saej2735}. Each transmission is independently lost with probability $p$. A delivered packet experiences
\begin{equation}d=d_0+\epsilon,\qquad \epsilon\sim\mathcal{N}(0,\sigma^2),\end{equation}
with negative delay samples clipped to zero. An optional two-state good/bad process represents correlated loss episodes.

The default DSRC-like profile uses $(p,d_0,\sigma)=(0.10,35,25)$ ms, whereas the C-V2X-like profile uses $(0.03,30,10)$ ms. These values are experimental inputs chosen to represent a higher-loss/higher-jitter regime and a lower-loss/lower-jitter regime. They are not measurements of all deployments.

\subsection{Attack and defense model}
Spoofing injects beacons with unrealistic kinematics during 15--45 s. A Sybil attacker adds $K\in\{0,5,10,20\}$ plausible identities at approximately 10 Hz per identity. The receiver accepts a message only when
\begin{equation}v\le v_{\max},\quad |a_x|\le a_{\max},\quad |\dot\psi|\le \dot\psi_{\max}.
\end{equation}
The defaults are $v_{\max}=60$ m/s, $a_{\max}=8$ m/s$^2$, and $\dot\psi_{\max}=1.5$ rad/s. To model load sensitivity, each extra sender adds 0.005 to effective loss and 0.2 ms to jitter.

\begin{figure*}[t]\centering\includegraphics[width=0.93\textwidth]{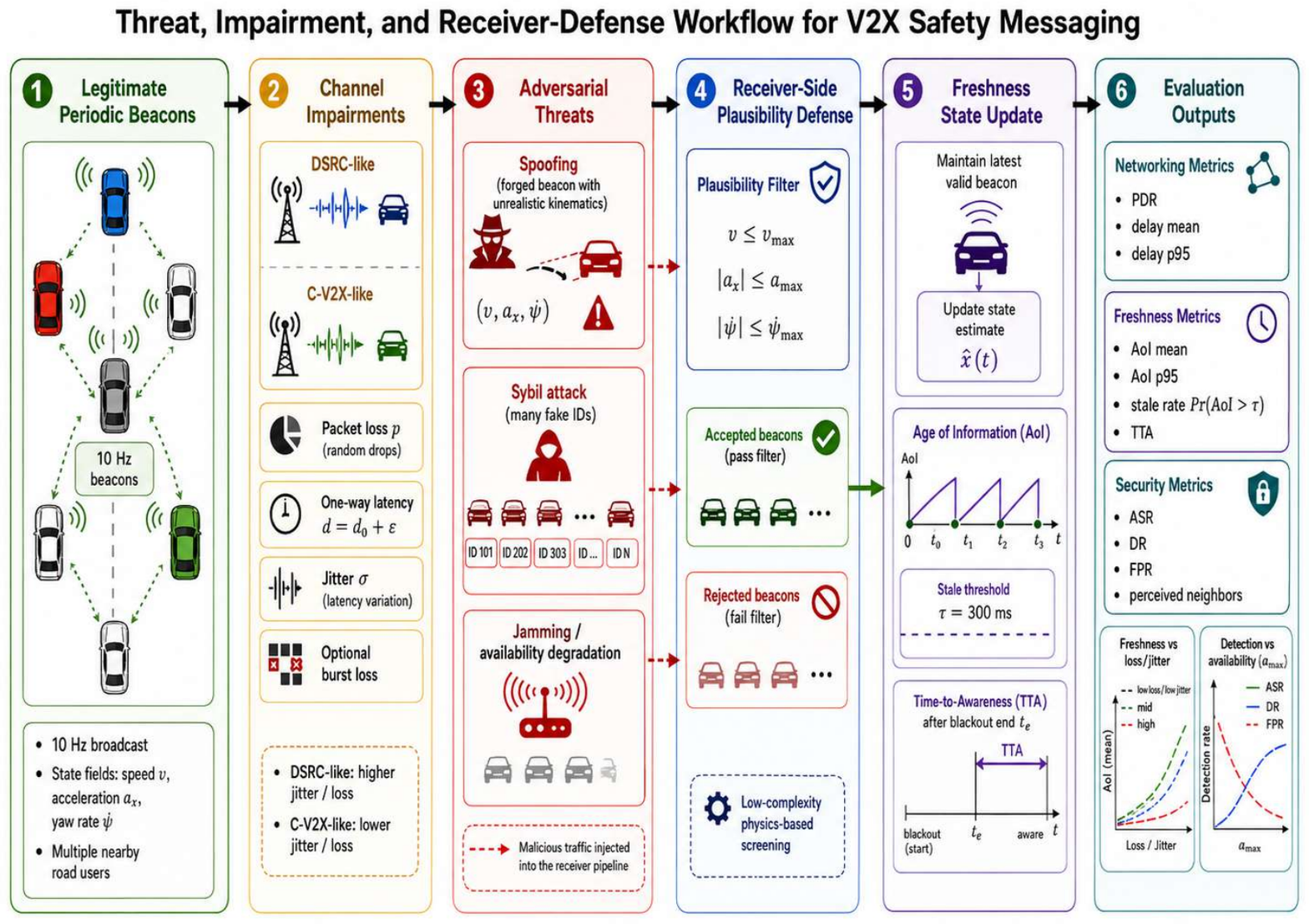}\caption{Threat, impairment, and defense flow. The kinematic plausibility check is a lightweight baseline; it does not replace authentication, credential management, or richer misbehavior detection.}\label{fig:securityflow}\end{figure*}

\begin{table}[t]
\centering
\caption{Core simulation parameters.}
\label{tab:params}
\small
\begin{tabularx}{\columnwidth}{@{}lX@{}}
\toprule
Parameter & Value \\
\midrule
Vehicles / duration & 20 / 60 s \\
Beacon rate & 10 Hz \\
Loss sweep & $0$--$0.25$ \\
Jitter sweep & $0$--$40$ ms \\
AoI grid / stale threshold & 10 ms / 300 ms \\
Blackout end time & 20 s \\
Sybil identities $K$ & 0, 5, 10, 20 \\
Reported runs & One configuration per sweep point \\
\bottomrule
\end{tabularx}
\end{table}

\section{Metrics}
For legitimate traffic, $\PDR=N_{\rm recv}/N_{\rm sent}$. End-to-end delay is $t_{\rm recv}-t_{\rm gen}$. If $u(t)$ is the generation time of the newest received beacon, then
\begin{align}
\AoI(t) &= t-u(t),\\
\mathrm{StaleRate} &= \Pr[\AoI(t)>300\ \mathrm{ms}].
\end{align}
TTA is the interval from the configured blackout end time to the first valid post-blackout reception. Security metrics are $\ASR=\Pr(\mathrm{accepted}|\mathrm{spoof})$, $\DR=1-\ASR$, and $\FPR=\Pr(\mathrm{rejected}|\mathrm{legitimate})$.

\section{Results}
\subsection{Delay and freshness sensitivity}
\begin{figure}[t]\centering\includegraphics[width=\linewidth]{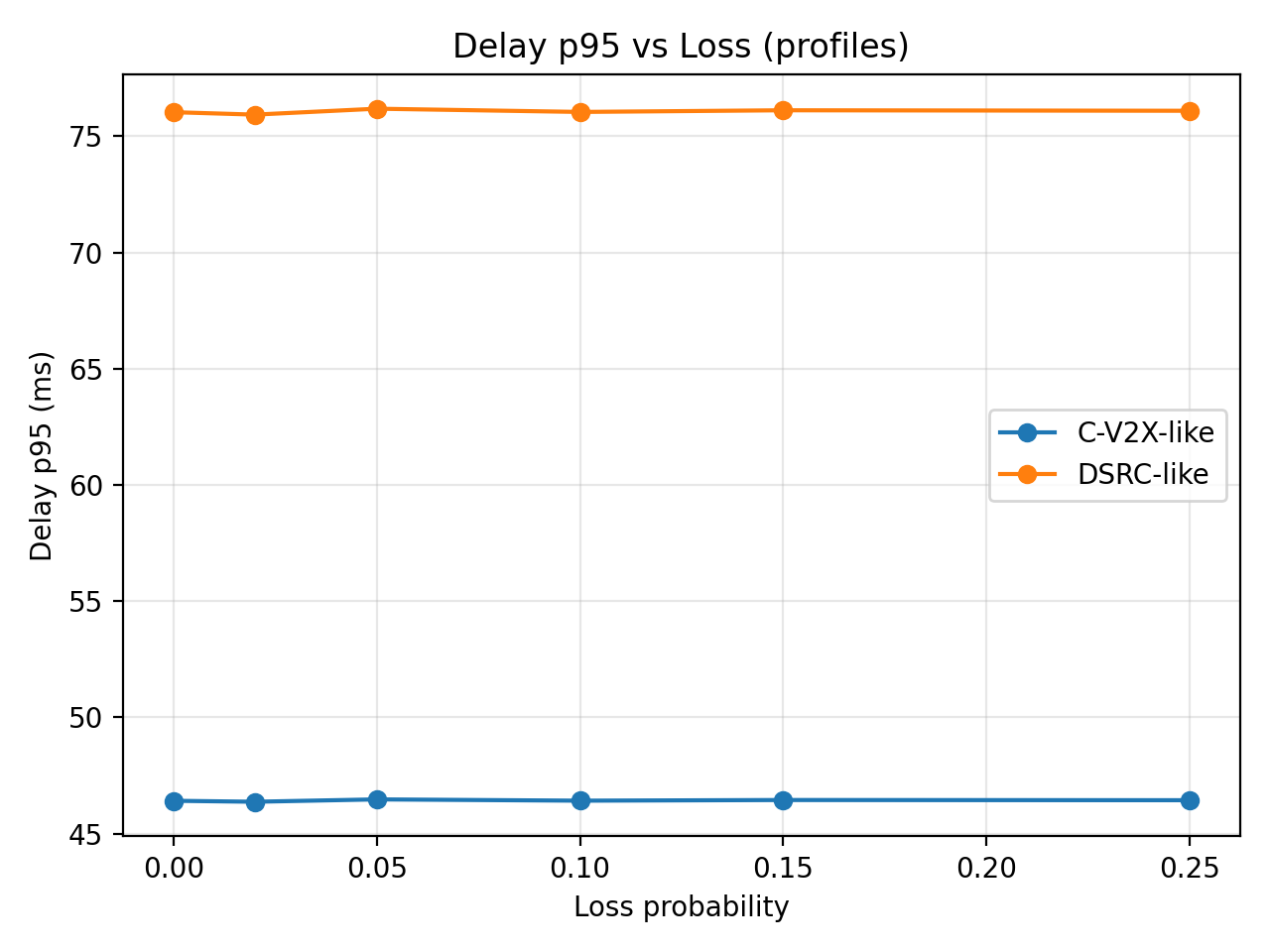}\caption{Delay p95 versus loss probability. Loss controls delivery but does not alter the latency distribution of packets that arrive in this model.}\label{fig:delayloss}\end{figure}

\begin{figure}[t]\centering\includegraphics[width=\linewidth]{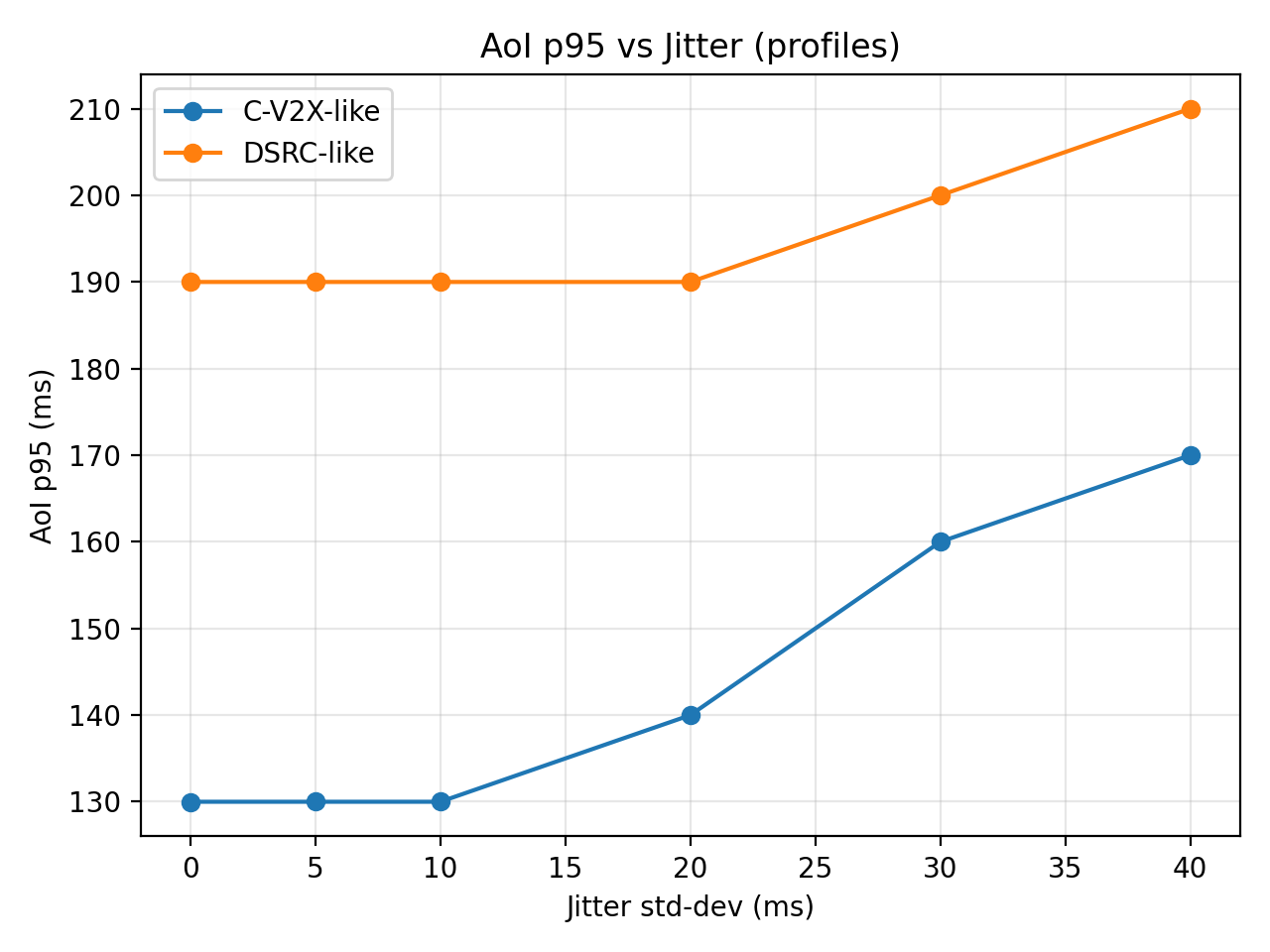}\caption{AoI p95 versus jitter standard deviation.}\label{fig:aoijitter}\end{figure}

\begin{figure}[t]\centering\includegraphics[width=\linewidth]{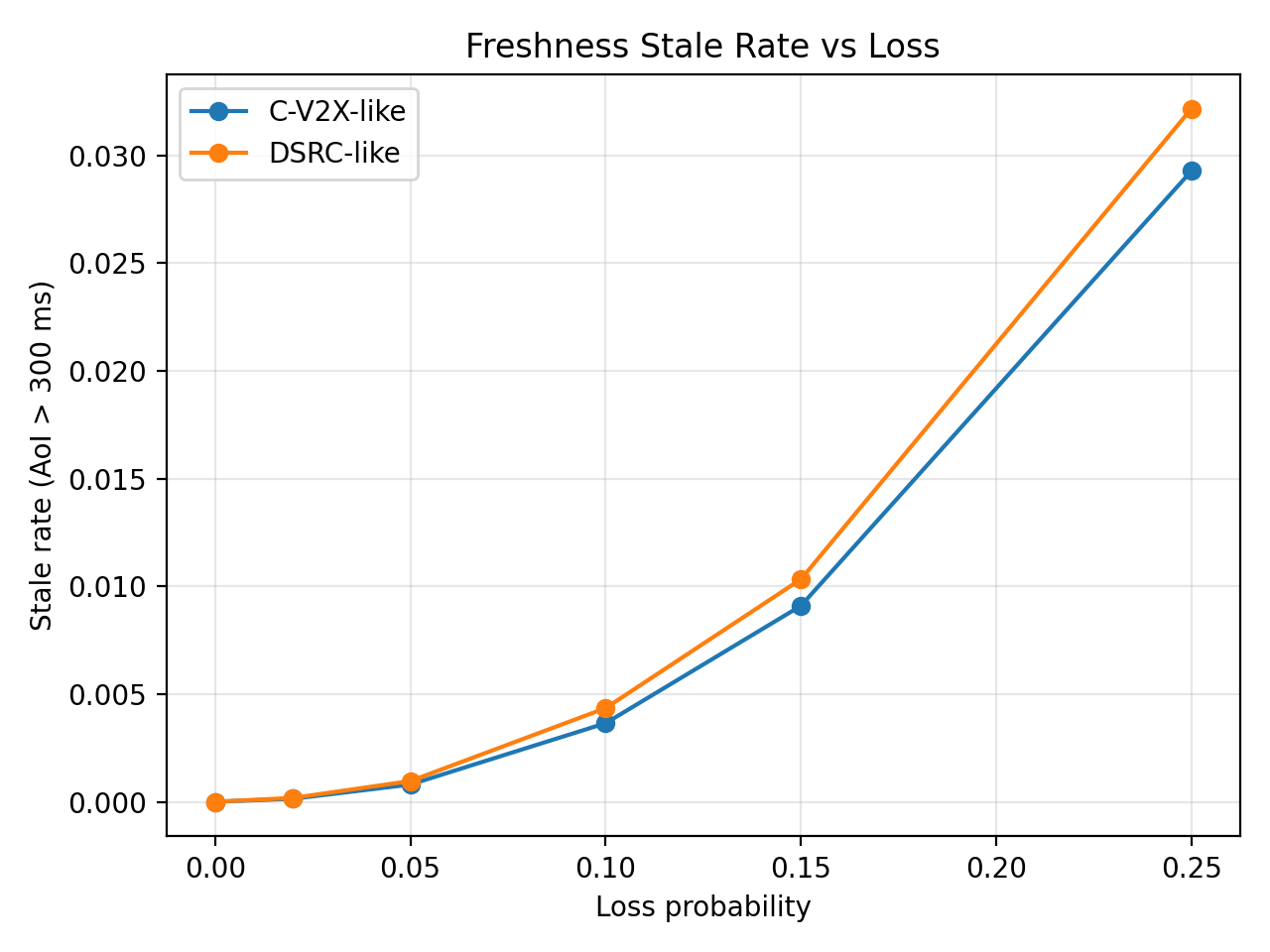}\caption{Stale rate versus loss probability for a 300-ms freshness threshold.}\label{fig:staleloss}\end{figure}

Figures~\ref{fig:delayloss}--\ref{fig:staleloss} present the primary networking sweeps. Delay p95 remains nearly constant as independent loss increases because the delay distribution of delivered packets is unchanged. In contrast, missed consecutive updates increase stale-state probability. Increasing jitter raises the AoI tail, with the DSRC-like profile remaining higher under the selected baseline parameters.


At zero loss, TTA p95 is approximately 47 ms for C-V2X-like and 78 ms for DSRC-like. At $p=0.25$, it increases to about 167 ms and 200 ms, respectively, because the first post-blackout beacon can also be lost.

\begin{table}[t]\centering\caption{Representative loss-sweep results.}\label{tab:loss}\begin{tabular}{lcccc}\toprule Profile & $p$ & PDR & AoI p95 & Stale\\\midrule C-V2X-like & 0.00 & 1.000 & 130 ms & 0.0000\\C-V2X-like & 0.15 & 0.850 & 140 ms & 0.0073\\DSRC-like & 0.00 & 1.000 & 190 ms & 0.0000\\DSRC-like & 0.15 & 0.850 & 190 ms & 0.0080\\\bottomrule\end{tabular}\end{table}

\subsection{Spoof detection trade-off}
\begin{figure}[t]\centering\includegraphics[width=\linewidth]{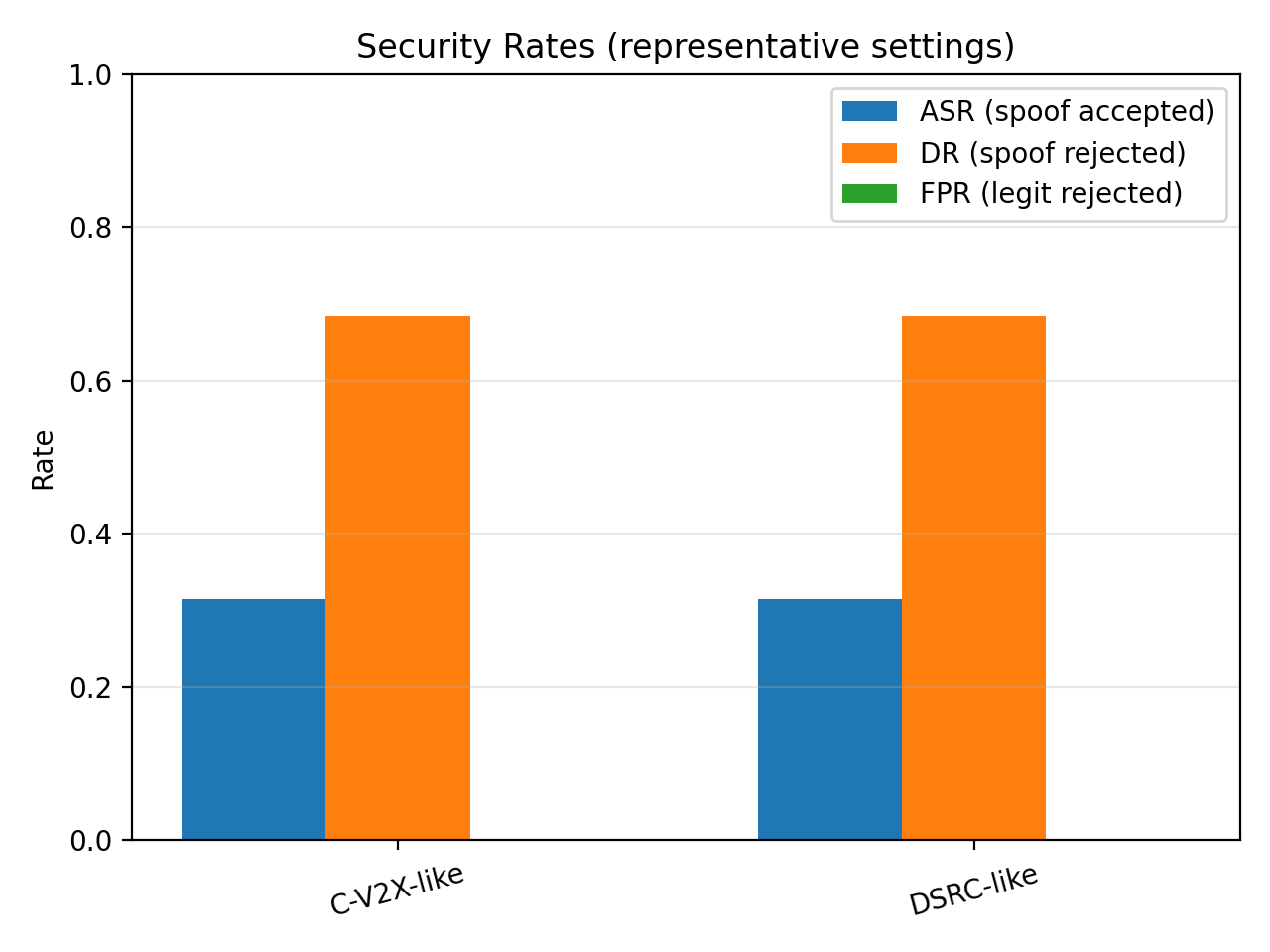}\caption{Representative attack success, detection, and false-positive rates.}\label{fig:securityrates}\end{figure}

\begin{figure}[t]\centering\includegraphics[width=\linewidth]{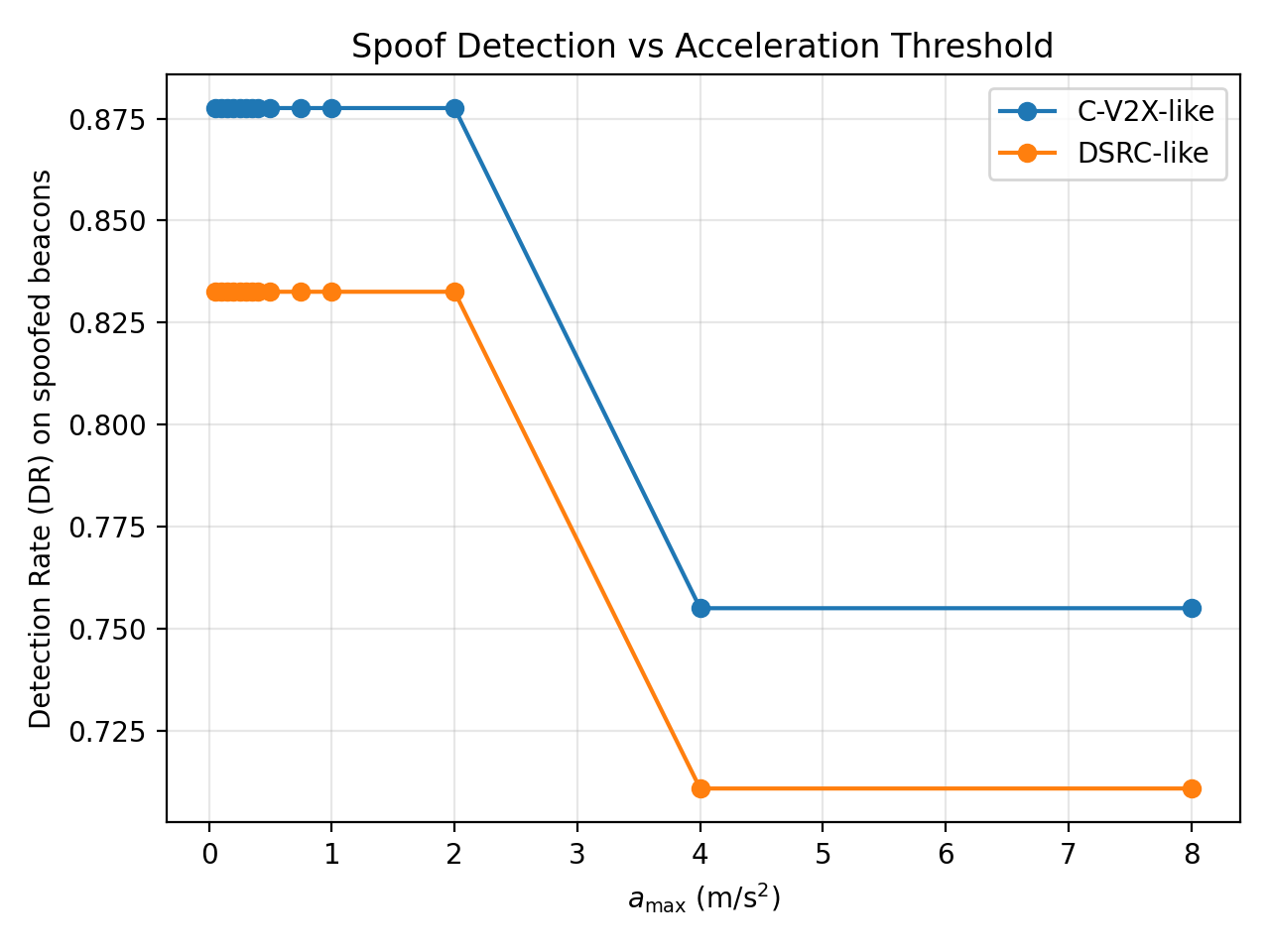}\caption{Spoof detection rate versus the acceleration plausibility limit.}\label{fig:dr}\end{figure}

\begin{figure}[t]\centering\includegraphics[width=\linewidth]{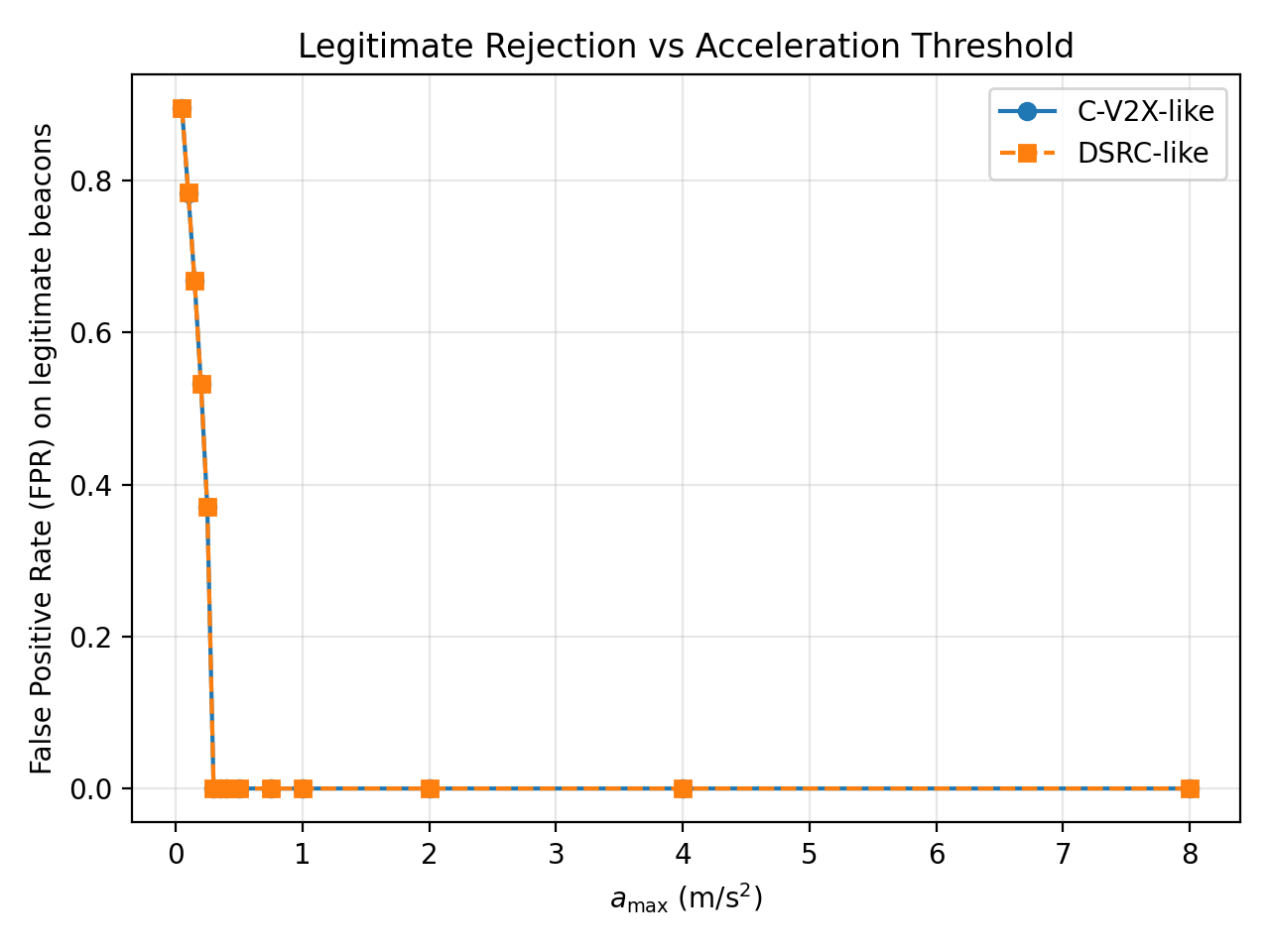}\caption{Legitimate-message false-positive rate versus the acceleration plausibility limit.}\label{fig:fpr}\end{figure}

Under the default bounds, the plausibility filter rejects about 68\% of injected spoof messages while producing near-zero false positives in the simulated legitimate trajectory model. Figures~\ref{fig:securityrates}--\ref{fig:fpr} show why a single operating point is insufficient: tighter acceleration limits improve detection but rapidly reject legitimate beacons. The overlap of the FPR curves is expected because the filter acts on kinematics rather than the channel label.


\subsection{Sybil load impact}
\begin{figure}[t]\centering\includegraphics[width=\linewidth]{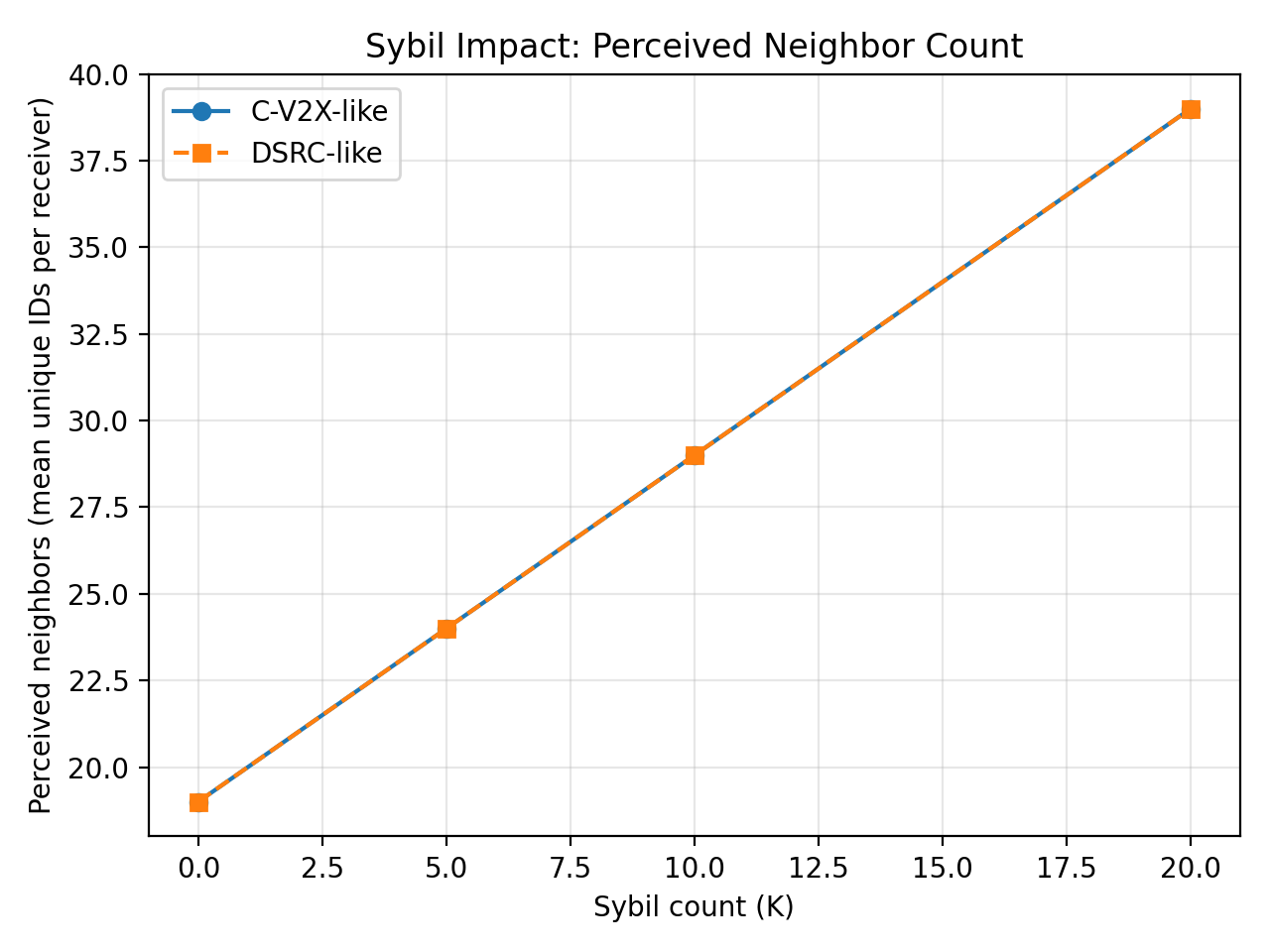}\caption{Mean perceived neighbor count versus injected Sybil identities.}\label{fig:neighbors}\end{figure}

\begin{figure}[t]\centering\includegraphics[width=\linewidth]{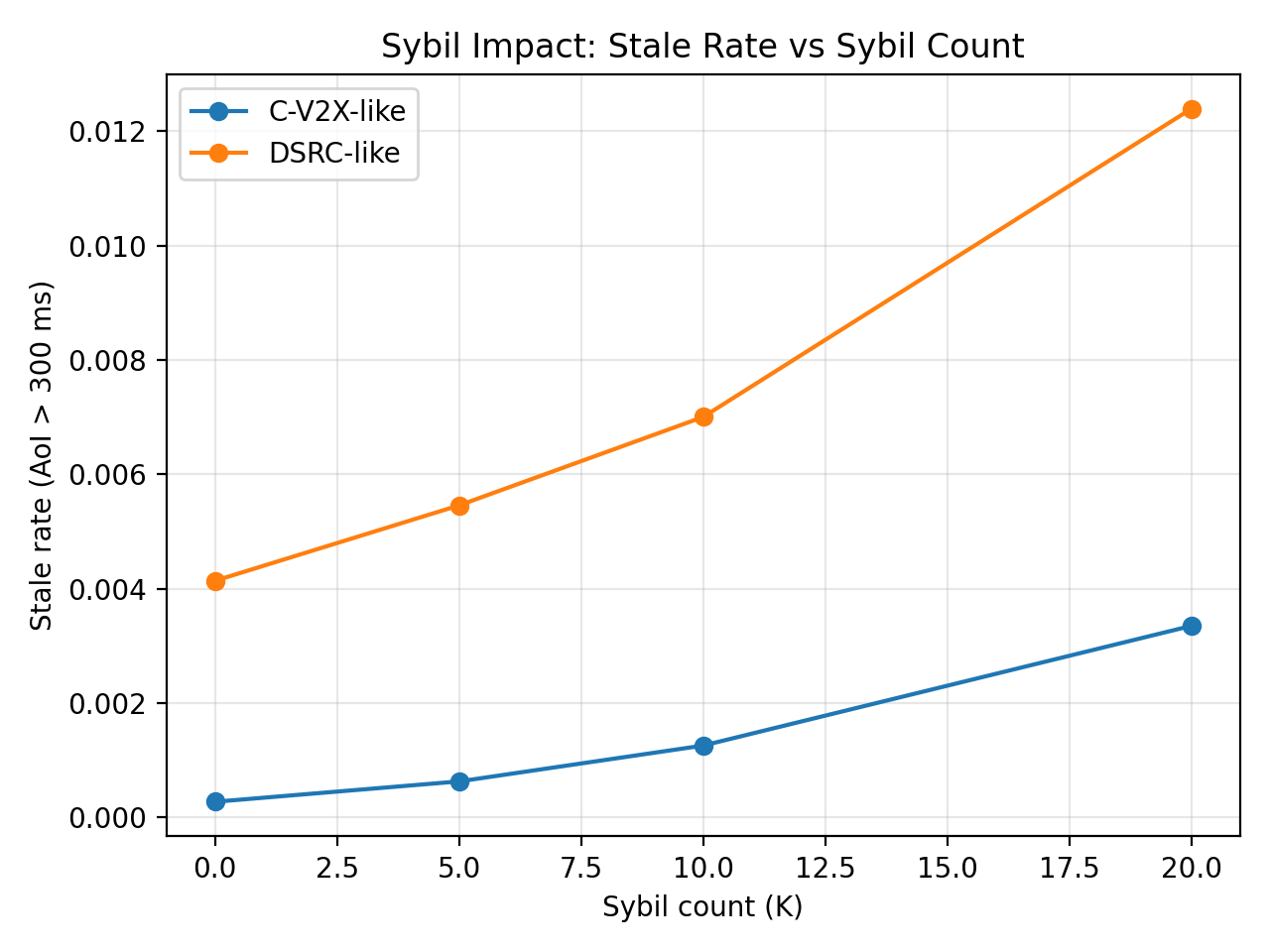}\caption{Stale rate versus Sybil identity count under the load proxy.}\label{fig:sybilstale}\end{figure}

\begin{figure}[t]\centering\includegraphics[width=\linewidth]{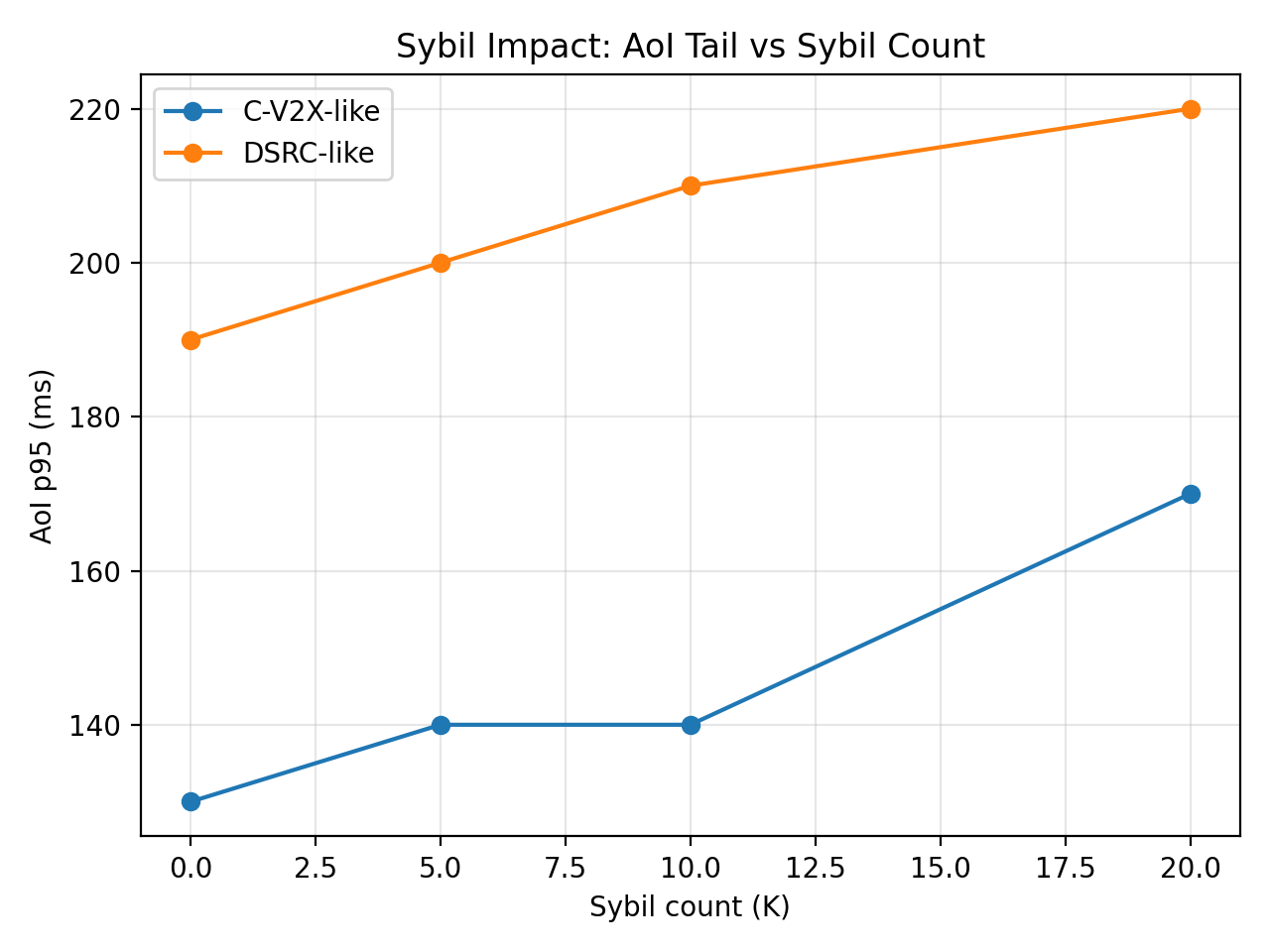}\caption{AoI p95 versus Sybil identity count under the load proxy.}\label{fig:sybilaoi}\end{figure}

Plausible Sybil identities can pass the kinematic filter. The perceived neighbor count therefore grows almost linearly with $K$. Under the load proxy, increasing $K$ also increases stale rate and AoI p95, as shown in Figs.~\ref{fig:neighbors}--\ref{fig:sybilaoi}. At $K=20$, the mean perceived neighbor count rises from 19 to 39; AoI p95 reaches 170 ms for C-V2X-like and 220 ms for DSRC-like.


\section{Discussion and Validity}
The experiments support three narrow conclusions. First, in periodic beaconing, independent packet loss is a strong driver of stale-state events because consecutive misses extend the inter-update interval. Second, jitter primarily changes delay and AoI tails. Third, physical plausibility filtering can reject crude spoofing but cannot reliably identify plausible Sybil identities.

The results do not establish a universal performance ranking between DSRC and C-V2X. The simulator omits contention backoff, resource scheduling, modulation and coding, channel estimation, hidden terminals, realistic mobility coupling, and packet-size effects. A standards-compliant study should use tools such as ns-3, Veins, or LTEV2Vsim-style models and should calibrate propagation and traffic density assumptions~\cite{cecchini2017lte}. The one-run sweep design also does not quantify stochastic confidence intervals. Future work should repeat each condition over multiple seeds, model frame- or scenario-level variation, and report mean and dispersion.

Security validity is likewise limited. The attacker uses simplified forged kinematics, and the defense considers only hard thresholds. Authentication and pseudonym management remain necessary~\cite{khodaei2015key}, while richer detectors use temporal consistency, neighbor cross-checking, reputation, and learned features~\cite{van2016survey,bouchouia2023survey}. Jamming and coordinated attacks also require explicit radio and adversarial models~\cite{grover2014jamming}.

\section{Reproducibility Guidance}
A faithful reproduction should preserve the beacon rate, run duration, receiver-sender accounting, random-number seeds, and the order in which impairment and security filters are applied. PDR must exclude spoofed and Sybil messages from its denominator and numerator. AoI should be evaluated on a time grid finer than the beacon period; otherwise, percentile values become strongly quantized. For each sender, the receiver should update its cached generation timestamp only after a message is delivered and accepted. The blackout experiment should measure the first valid post-$t_e$ reception rather than the first transmission. Finally, each sweep should change one factor while holding the remaining profile parameters fixed.

For a stronger release, the source package should include simulation code, exact seeds, generated CSV files, and plotting scripts. Repeated runs should report confidence intervals or standard deviations, especially for tail metrics and low-probability stale events. Parameter files should distinguish physical assumptions from scenario choices so that alternative profiles can be evaluated without changing metric definitions.

\section{Implications for Cooperative Applications}
Intersection-awareness applications are sensitive to stale-rate tails because a receiver may continue extrapolating an outdated trajectory while vehicles approach a conflict point. Platooning places additional emphasis on low jitter and predictable recovery, since irregular update intervals can increase controller conservatism or spacing. Cooperative perception introduces larger payloads and stronger channel-load coupling, so the simple load proxy used here should be replaced by packet-size-aware scheduling and queueing. Across these cases, AoI complements PDR: two channels with similar delivery ratios can produce different freshness when delay variability and loss correlation differ.

The security results also show that availability and trust cannot be optimized independently. A threshold that rejects more spoofed beacons can simultaneously suppress legitimate high-dynamics maneuvers. Context-aware thresholds, temporal consistency checks, and multi-source corroboration are therefore more promising than a single global bound. Sybil behavior further illustrates that individually plausible packets can still be collectively malicious, motivating identity-aware and neighborhood-consistency mechanisms.

\section{Detailed Experimental Configuration}
Table~\ref{tab:fullparams} records the parameters required to reconstruct the reported sweeps. Legitimate motion is generated from smooth time-varying signals that remain within normal operating bounds. The attacker uses one spoofing identity (ID 999) and a configurable Sybil identity block beginning at ID 2000. The stale threshold is intentionally larger than one beacon period so that an isolated late packet does not automatically count as a stale-state event. The 10-ms AoI grid is used only for evaluation and does not change the 100-ms beacon generation interval.

\begin{table*}[t]
\centering
\caption{Complete parameter set used in the application-layer experiments.}
\label{tab:fullparams}
\scriptsize
\begin{tabularx}{\textwidth}{@{}p{0.12\textwidth}p{0.34\textwidth}X@{}}
\toprule
Category & Parameter & Value \\
\midrule
Traffic & Legitimate vehicles / duration / beacon rate & 20 / 60 s / 10 Hz \\
State & Beacon fields & speed, longitudinal acceleration, yaw rate \\
Freshness & AoI grid / stale threshold / blackout end & 10 ms / 300 ms / 20 s \\
DSRC-like & base loss / base delay / jitter & 0.10 / 35 ms / 25 ms \\
C-V2X-like & base loss / base delay / jitter & 0.03 / 30 ms / 10 ms \\
Sweeps & loss / jitter / Sybil count & $\{0,.02,.05,.10,.15,.25\}$ / $\{0,5,10,20,30,40\}$ ms / $\{0,5,10,20\}$ \\
Attack & active window / spoof identity / rate & 15--45 s / 999 / about 10 Hz \\
Filter & $v_{\max}$ / $a_{\max}$ / $|\dot\psi|_{\max}$ & 60 m/s / 8 m/s$^2$ / 1.5 rad/s \\
Threshold study & tested $a_{\max}$ values & $0.05,0.10,0.15,0.20,0.25,0.30,0.35,0.40,0.50,0.75,1,2,4,8$ \\
Load proxy & added loss / added jitter per sender & 0.005 / 0.2 ms \\
\bottomrule
\end{tabularx}
\end{table*}

\section{Additional Numerical Results}
Table~\ref{tab:additional} preserves representative operating points from each sweep. They are included to make the plots machine-checkable and to avoid relying solely on visual interpolation. In the jitter sweep, PDR remains fixed at the profile-specific base loss because only $\sigma$ is changed. In the loss sweep, delay p95 remains almost unchanged because delivered-packet latency is sampled independently of the Bernoulli loss event. These properties are consequences of the chosen model and should not be generalized to systems where congestion jointly affects loss, queueing, and scheduling.

\begin{table*}[t]
\centering
\caption{Representative numerical operating points from the jitter, blackout-recovery, and Sybil-load experiments.}
\label{tab:additional}
\scriptsize
\begin{minipage}[t]{0.38\textwidth}
\centering
\textbf{(a) Jitter sweep}\\[2pt]
\setlength{\tabcolsep}{2pt}
\begin{tabular}{@{}lrrrr@{}}
\toprule
Profile & $\sigma$ & PDR & Delay & AoI\\
\midrule
C-V2X & 0 ms  & 0.970 & 30.0 ms  & 130 ms\\
C-V2X & 20 ms & 0.970 & 62.8 ms  & 140 ms\\
C-V2X & 40 ms & 0.970 & 95.6 ms  & 170 ms\\
DSRC & 0 ms  & 0.901 & 35.0 ms  & 190 ms\\
DSRC & 20 ms & 0.901 & 67.8 ms  & 190 ms\\
DSRC & 40 ms & 0.901 & 100.7 ms & 210 ms\\
\bottomrule
\end{tabular}
\end{minipage}\hfill
\begin{minipage}[t]{0.27\textwidth}
\centering
\textbf{(b) Time-to-awareness}\\[2pt]
\setlength{\tabcolsep}{2.5pt}
\begin{tabular}{@{}lrrr@{}}
\toprule
Profile & $p$ & Mean & p95\\
\midrule
C-V2X & 0.00 & 30.28 & 47.33\\
C-V2X & 0.25 & 57.44 & 166.90\\
DSRC & 0.00 & 36.39 & 78.32\\
DSRC & 0.25 & 61.74 & 200.00\\
\bottomrule
\multicolumn{4}{r}{Times in ms.}
\end{tabular}
\end{minipage}\hfill
\begin{minipage}[t]{0.31\textwidth}
\centering
\textbf{(c) Sybil-load sweep}\\[2pt]
\setlength{\tabcolsep}{2pt}
\begin{tabular}{@{}lrrrr@{}}
\toprule
Profile & $K$ & Neigh. & AoI & Stale\\
\midrule
C-V2X & 0  & 19 & 130 & 0.0003\\
C-V2X & 10 & 29 & 140 & 0.0013\\
C-V2X & 20 & 39 & 170 & 0.0034\\
DSRC & 0  & 19 & 190 & 0.0041\\
DSRC & 10 & 29 & 210 & 0.0070\\
DSRC & 20 & 39 & 220 & 0.0124\\
\bottomrule
\multicolumn{5}{r}{AoI values in ms.}
\end{tabular}
\end{minipage}
\end{table*}

\subsection{Recommended extensions}
A standards-oriented follow-up should separate periodic awareness messages from richer cooperative-perception payloads, explicitly model packet size and channel occupancy, and compare contention-based and scheduled access under identical mobility traces. A security-oriented follow-up should add replay, gradual drift, coordinated Sybil trajectories, and attackers that remain within simple kinematic bounds. Evaluations should report receiver operating characteristics, calibration, detection delay, and the effect of false alarms on the downstream driving function.

\section{Conclusion}
This paper presented a reproducible application-layer study of V2X message freshness and security under controlled DSRC-like and C-V2X-like impairment profiles. Loss increased stale-state probability and recovery delay, while jitter increased delay and AoI tails. A kinematic plausibility filter exposed a clear detection-availability trade-off and failed to block plausible Sybil identities. The resulting framework is best viewed as an interpretable baseline for future standards-compliant simulation, repeated-run statistical analysis, and stronger misbehavior detection.

\IEEEtriggeratref{22}
\bibliographystyle{IEEEtran}
\bibliography{refs}

@manual{ieee80211p,
  title        = {{IEEE Standard for Information Technology--Telecommunications and Information Exchange Between Systems--Local and Metropolitan Area Networks--Specific Requirements, Part 11: Amendment 6: Wireless Access in Vehicular Environments}},
  organization = {IEEE},
  number       = {IEEE Std 802.11p-2010},
  year         = {2010},
  doi          = {10.1109/IEEESTD.2010.5514475}
}

@manual{ieee1609_3,
  title        = {{IEEE Standard for Wireless Access in Vehicular Environments (WAVE)--Networking Services}},
  organization = {IEEE},
  number       = {IEEE Std 1609.3-2016},
  year         = {2016},
  doi          = {10.1109/IEEESTD.2016.7458115}
}

@manual{saej2735,
  title        = {{V2X Communications Message Set Dictionary}},
  organization = {SAE International},
  number       = {SAE J2735},
  year         = {2023}
}

@techreport{3gpp36885,
  author      = {{3GPP}},
  title       = {{Study on LTE-Based V2X Services}},
  institution = {3rd Generation Partnership Project (3GPP)},
  number      = {TR 36.885, Release 14},
  year        = {2016}
}

@techreport{3gpp37985,
  author      = {{3GPP}},
  title       = {{Overall Description of Radio Access Network (RAN) Aspects for Vehicle-to-Everything (V2X) Based on LTE and NR}},
  institution = {3rd Generation Partnership Project (3GPP)},
  number      = {TR 37.985, Release 16},
  year        = {2019}
}

@article{sun2017update,
  author  = {Sun, Yin and Uysal-Biyikoglu, Elif and Yates, Roy D. and Koksal, C. Emre and Shroff, Ness B.},
  title   = {Update or Wait: How to Keep Your Data Fresh},
  journal = {IEEE Transactions on Information Theory},
  volume  = {63},
  number  = {11},
  pages   = {7492--7508},
  year    = {2017},
  doi     = {10.1109/TIT.2017.2735804}
}

@article{yates2021aoi,
  author  = {Yates, Roy D. and Sun, Yin and Brown, D. Richard, III and Kaul, Sanjit K. and Modiano, Eytan and Ulukus, Sennur},
  title   = {Age of Information: An Introduction and Survey},
  journal = {IEEE Journal on Selected Areas in Communications},
  volume  = {39},
  number  = {5},
  pages   = {1183--1210},
  year    = {2021},
  doi     = {10.1109/JSAC.2021.3065072}
}

@inproceedings{kaul2012realtime,
  author    = {Kaul, Sanjit and Yates, Roy and Gruteser, Marco},
  title     = {Real-Time Status: How Often Should One Update?},
  booktitle = {Proceedings of IEEE INFOCOM},
  pages     = {2731--2735},
  year      = {2012},
  doi       = {10.1109/INFCOM.2012.6195689}
}

@article{kenney2011dsrc,
  author  = {Kenney, John B.},
  title   = {Dedicated Short-Range Communications ({DSRC}) Standards in the United States},
  journal = {Proceedings of the IEEE},
  volume  = {99},
  number  = {7},
  pages   = {1162--1182},
  year    = {2011},
  doi     = {10.1109/JPROC.2011.2132790}
}

@article{molisch2011vehicular,
  author  = {Molisch, Andreas F. and Tufvesson, Fredrik and Karedal, Johan and Mecklenbr{\"a}uker, Christoph F.},
  title   = {A Survey on Vehicle-to-Vehicle Propagation Channels},
  journal = {IEEE Wireless Communications},
  volume  = {16},
  number  = {6},
  pages   = {12--22},
  year    = {2009},
  doi     = {10.1109/MWC.2009.5361174}
}

@article{bazzi2017ieee,
  author  = {Bazzi, Alessandro and Masini, Barbara M. and Zanella, Alberto and Pasolini, Gianni},
  title   = {{IEEE 802.11p} for Cellular Offloading in Vehicular Sensor Networks},
  journal = {Computer Communications},
  volume  = {60},
  pages   = {97--108},
  year    = {2015},
  doi     = {10.1016/j.comcom.2015.01.012}
}

@inproceedings{cecchini2017lte,
  author    = {Cecchini, Giammarco and Bazzi, Alessandro and Masini, Barbara M. and Zanella, Alberto},
  title     = {{LTEV2Vsim}: An {LTE-V2V} Simulator for the Investigation of Resource Allocation for Cooperative Awareness},
  booktitle = {2017 5th IEEE International Conference on Models and Technologies for Intelligent Transportation Systems (MT-ITS)},
  pages     = {80--85},
  year      = {2017},
  doi       = {10.1109/MTITS.2017.8005625}
}

@article{naik2019c,
  author  = {Naik, Gaurang and Choudhury, Biplav and Park, Jung-Min},
  title   = {{IEEE 802.11bd} and {5G NR V2X}: Evolution of Radio Access Technologies for {V2X} Communications},
  journal = {IEEE Access},
  volume  = {7},
  pages   = {70169--70184},
  year    = {2019},
  doi     = {10.1109/ACCESS.2019.2919489}
}

@article{seo2016lte,
  author  = {Seo, Hanbyul and Lee, Ki-Dong and Yasukawa, Shinpei and Peng, Ying and Sartori, Philippe},
  title   = {{LTE} Evolution for Vehicle-to-Everything Services},
  journal = {IEEE Communications Magazine},
  volume  = {54},
  number  = {6},
  pages   = {22--28},
  year    = {2016},
  doi     = {10.1109/MCOM.2016.7497762}
}

@article{abboud2016interworking,
  author  = {Abboud, Khadige and Omar, Hassan Aboubakr and Zhuang, Weihua},
  title   = {Interworking of {DSRC} and Cellular Network Technologies for {V2X} Communications: A Survey},
  journal = {IEEE Transactions on Vehicular Technology},
  volume  = {65},
  number  = {12},
  pages   = {9457--9470},
  year    = {2016},
  doi     = {10.1109/TVT.2016.2591558}
}

@article{boban2018use,
  author  = {Boban, Mate and Kousaridas, Apostolos and Manolakis, Konstantinos and Eichinger, Josef and Xu, Wen},
  title   = {Connected Roads of the Future: Use Cases, Requirements, and Design Considerations for Vehicle-to-Everything Communications},
  journal = {IEEE Vehicular Technology Magazine},
  volume  = {13},
  number  = {3},
  pages   = {110--123},
  year    = {2018},
  doi     = {10.1109/MVT.2017.2777259}
}

@article{lu2014connected,
  author  = {Lu, Ning and Cheng, Nan and Zhang, Ning and Shen, Xuemin and Mark, Jon W.},
  title   = {Connected Vehicles: Solutions and Challenges},
  journal = {IEEE Internet of Things Journal},
  volume  = {1},
  number  = {4},
  pages   = {289--299},
  year    = {2014},
  doi     = {10.1109/JIOT.2014.2327587}
}

@article{petit2015potential,
  author  = {Petit, Jonathan and Shladover, Steven E.},
  title   = {Potential Cyberattacks on Automated Vehicles},
  journal = {IEEE Transactions on Intelligent Transportation Systems},
  volume  = {16},
  number  = {2},
  pages   = {546--556},
  year    = {2015},
  doi     = {10.1109/TITS.2014.2342271}
}

@article{khodaei2015key,
  author  = {Khodaei, Mohammad and Papadimitratos, Panos},
  title   = {The Key to Intelligent Transportation: Identity and Credential Management in Vehicular Communication Systems},
  journal = {IEEE Vehicular Technology Magazine},
  volume  = {10},
  number  = {4},
  pages   = {63--69},
  year    = {2015},
  doi     = {10.1109/MVT.2015.2480047}
}

@article{van2016survey,
  author  = {van der Heijden, Rens W. and Dietzel, Stefan and Leinm{\"u}ller, Tim and Kargl, Frank},
  title   = {Survey on Misbehavior Detection in Cooperative Intelligent Transportation Systems},
  journal = {IEEE Communications Surveys \& Tutorials},
  volume  = {21},
  number  = {1},
  pages   = {779--811},
  year    = {2019},
  doi     = {10.1109/COMST.2018.2873088}
}

@article{bouchouia2023survey,
  author  = {Bouchouia, Mohammed Lamine and Labiod, Houda and Jelassi, Ons and Monteuuis, Jean-Philippe and Ben Jaballah, Wafa and Petit, Jonathan and Zhang, Zonghua},
  title   = {A Survey on Misbehavior Detection for Connected and Autonomous Vehicles},
  journal = {Vehicular Communications},
  volume  = {41},
  pages   = {100586},
  year    = {2023},
  doi     = {10.1016/j.vehcom.2023.100586}
}

@article{grover2014jamming,
  author  = {Grover, Kanika and Lim, Alvin and Yang, Qing},
  title   = {Jamming and Anti-Jamming Techniques in Wireless Networks: A Survey},
  journal = {International Journal of Ad Hoc and Ubiquitous Computing},
  volume  = {17},
  number  = {4},
  pages   = {197--215},
  year    = {2014},
  doi     = {10.1504/IJAHUC.2014.066419}
}

@article{raya2007securing,
  author  = {Raya, Maxim and Hubaux, Jean-Pierre},
  title   = {Securing Vehicular Ad Hoc Networks},
  journal = {Journal of Computer Security},
  volume  = {15},
  number  = {1},
  pages   = {39--68},
  year    = {2007},
  doi     = {10.3233/JCS-2007-15103}
}

@inproceedings{papadimitratos2008secure,
  author    = {Papadimitratos, Panos and Gligor, Virgil and Hubaux, Jean-Pierre},
  title     = {Securing Vehicular Communications---Assumptions, Requirements, and Principles},
  booktitle = {Proceedings of the Workshop on Embedded Security in Cars (ESCAR)},
  year      = {2006}
}

@article{hasrouny2017vanet,
  author  = {Hasrouny, Hamssa and Samhat, Ali Elhajj and Bassil, Carole and Laouiti, Anis},
  title   = {{VANet} Security Challenges and Solutions: A Survey},
  journal = {Vehicular Communications},
  volume  = {7},
  pages   = {7--20},
  year    = {2017},
  doi     = {10.1016/j.vehcom.2017.01.002}
}
\end{document}